\documentclass{article}

\usepackage{amsmath, amsthm, amssymb}
\usepackage{mathtools}
\usepackage{enumitem}
\usepackage{fullpage}
\usepackage{xcolor, tikz}
\usetikzlibrary{arrows.meta,positioning,calc}
\usepackage{hyperref, cleveref}
\hypersetup{
    colorlinks=true,
    linkcolor=blue,
    filecolor=magenta,
    urlcolor=cyan,
    citecolor=magenta,
}
\usepackage{soul}
\usepackage[most]{tcolorbox}
\usepackage{booktabs}
\usepackage[all]{hypcap}

\usepackage{thmtools}
\usepackage{thm-restate}

\newtheorem{theorem}{Theorem}

\newtheorem{remark}[theorem]{Remark}
\newtheorem{lemma}[theorem]{Lemma}
\newtheorem{corollary}[theorem]{Corollary}
\newtheorem{definition}[theorem]{Definition}

\newcommand{\rank}{\mathrm{rank}}
\newcommand{\adj}{\mathrm{adj}}
\newcommand{\cbra}[1]{\left\{#1\right\}}
\newcommand{\mbx}{\mathbf{x}}
\newcommand{\mby}{\mathbf{y}}

\newcommand{\LR}{\textsf{LINE-RIGID}}
\newcommand{\NLR}{\textsf{LINE-NON-RIGID}}

\title{A Generalization of Siegel's Lemma with an Application to \\ Point Placement}

\author{
Nikhil S. Mande\thanks{
University of Liverpool, United Kingdom.
\texttt{mande@liverpool.ac.uk}}
\and
Joe Morris\thanks{
University of Liverpool, United Kingdom.
\texttt{J.L.Morris3@liverpool.ac.uk}}
\and
Anish Mukherjee\thanks{
University of Liverpool, United Kingdom.
\texttt{anish.mukherjee@liverpool.ac.uk}}
}

\date{}

\begin{document}

\maketitle
\begin{abstract}
Siegel's lemma is a classical number-theoretic tool, with applications across Diophantine approximation, transcendental number theory, and arithmetic geometry. In its usual form, it guarantees small non-zero integral solutions to homogeneous linear systems. We prove an elementary avoidance version of Siegel's lemma for integer matrices with bounded entries, in which the desired solution must additionally avoid a prescribed family of hyperplanes. More precisely, we show that if the kernel of such a matrix contains a real vector on which each of an arbitrary finite family of specified linear functionals is non-zero, then the kernel also contains an integer vector of polynomial bit complexity with the same non-vanishing property.

We apply this arithmetic lemma to the point placement problem on the line. In this problem, a non-adaptive algorithm queries a set $S\subseteq \binom{[n]}{2}$ of pairwise distances and is correct if these distances determine every placement of the points uniquely up to translation and reflection. The query set $S$ is said to be line rigid if this is the case. We show that whenever $S$ is not line rigid, this failure has a small explicit geometric witness: there exist two non-equivalent integer embeddings of the $n$ points, with polynomial bit complexity, that agree on all queried distances.

The existence of such small witnesses is implicit in a recent result of Garamv{\"o}lgyi (Discrete Math., 2022); our proof gives a direct linear-algebraic route to this phenomenon, in contrast to the structural graph-theoretic arguments used in that work.

\end{abstract}
\section{Introduction}\label{sec:intro}
Siegel's lemma~\cite{Sie30} is a basic number-theoretic tool for producing small integral solutions to homogeneous linear systems. Siegel's lemma is a fundamental tool used in various areas such as transcendental number theory and Diophantine approximation~\cite{BV83,Chu84,Thu95}.
In one of its standard forms, Siegel's lemma says that if an integer matrix has more variables than independent equations, then its kernel contains a non-zero integer vector whose coordinates are not too large. In many applications, however, merely finding a non-zero vector in the kernel is not enough: one needs a small solution that also avoids certain degeneracies, such as coordinate collisions or the vanishing of specified linear forms. These requirements cannot be imposed by a direct application of the usual form of Siegel's lemma. Indeed, a condition such as $x_i\neq x_j$ is naturally expressed as $(x_i-x_j)^2>0$, an inequality constraint rather than an additional homogeneous linear equation. In this paper we prove an avoidance version of Siegel's lemma for integer matrices with bounded entries. 

For reference, we record a precise classical form. Let $M<N$, and let $A \in \mathbb{Z}^{M\times N}$ have rank $M$. Let $D$ be the positive greatest common divisor of the determinants of all $M\times M$ minors of $A$. The
Bombieri-Vaaler form of Siegel's lemma (follows from the stronger basis statement~\cite[Theorem~1]{BV83}) implies that there exists a non-zero vector $\mathbf{x} \in \mathbb{Z}^N$ such that
$$
A\mathbf{x}=0
\qquad\text{and}\qquad
\|\mathbf{x}\|_\infty
\leq
\left(D^{-1}\sqrt{\det(AA^\top)}\right)^{1/(N-M)}.
$$
The classical theorem guarantees a small non-zero integral kernel vector, whereas our application requires simultaneous avoidance of a prescribed polynomial-size family of hyperplanes. Siegel-type results with additional avoidance conditions over number fields were studied by Fukshansky~\cite{Fuk06, fukshansky2010algebraic}. Here we give an elementary, self-contained argument for general integer matrices with bounded entries.

The following is our main technical lemma.
\begin{lemma}[Main technical lemma]\label{lem:main}
Let $m,N$ be positive integers and let $A\in\mathbb Z^{m\times N}$ have rank $r<N$, with $|A_{ij}|\le B$ for some real $B\ge1$. Let $L_1,\ldots,L_t:\mathbb R^N\to\mathbb R$ be linear functionals, where $t\ge1$ is any integer. Suppose there exists $\mathbf z^*\in\ker(A)$ such that $L_a(\mathbf z^*)\ne0$ for all $a\in[t]$. Then there exists $\mathbf z\in\ker(A)\cap\mathbb Z^N$ such that $L_a(\mathbf z)\ne0$ for all $a\in[t]$ and
\[
\|\mathbf z\|_\infty\le (N-r)(t+1)B^r r^{r/2},
\]
where the factor $B^r r^{r/2}$ is interpreted as $1$ when $r=0$. Each coordinate has bit complexity
$O(\log N+\log(t+1)+r\log B+r\log(\max\{2,r\}))$.
\end{lemma}

Our lemma allows us to prescribe any finite family of forbidden hyperplanes and find a small integral point in the kernel avoiding all of them. Its coordinate bound depends linearly on the number of functionals. The proof has two steps. We first construct integer vectors with small coordinates that span the real kernel. When the rank is positive, Cramer's rule allows us to express their coordinates as determinants of square submatrices of the original matrix, up to sign. Hadamard's inequality~\cite{Had93} then provides a bound on each coordinate. We next consider linear combinations of these vectors with integer coefficients chosen from $[t+1]$. For each functional, a counting argument bounds the number of coefficient choices for which that functional vanishes. The total number of forbidden choices is smaller than the number of available choices, so some combination avoids every functional. This combination is integral, and the triangle inequality bounds its coordinates.
Our proof has a similar flavour to the classical argument showing that every linear threshold function admits an equivalent representation with polynomial-bit integer weights~\cite{Mur71}.

We now describe our main application, which comes from the point placement problem on the line~\cite{Dam03}.

\begin{tcolorbox}[title=Point Placement Problem on a Line]
\phantomsection\label{box:pp}
Given pairwise distinct points $p_1,\ldots,p_n\in\mathbb{R}$ at unknown locations, the goal is to reconstruct their placement on the line, up to translation and reflection. An algorithm chooses a set $S\subseteq\binom{[n]}{2}$ and is given the distances $\cbra{|p_i-p_j| : \cbra{i,j}\in S}$. The algorithm is said to be correct if, for every placement of the points, this distance data uniquely determines the placement up to translation and reflection.
\end{tcolorbox}

The query set $S$ naturally defines a graph $G=([n],S)$, with an edge $\cbra{i,j}$ present exactly when the distance $|p_i-p_j|$ is queried. In this language, correctness of the query scheme is precisely the assertion that $G$ is \emph{line rigid}~\cite{Dam03}: for every edge-length assignment $b\in\mathbb{R}_{> 0}^S$, any two valid embeddings $x,y\in\mathbb{R}^n$ satisfying
\[
|x_i-x_j|=b_{ij}=|y_i-y_j| \qquad \forall \cbra{i,j}\in S
\]
are equivalent up to translation and reflection. Equivalently, no edge-length assignment on $S$ admits two non-equivalent valid realizations on the line.

The point placement problem is motivated in part by biological applications. In physical mapping of DNA, one often seeks to determine the relative positions of markers along a DNA molecule from partial distance information; fluorescent in situ hybridization (FISH) is one experimental technique that gives rise to such distance constraints. We refer the reader to~\cite[Section~1]{CLSY07} for further discussion of this connection. The problem is also closely related to classical reconstruction questions in computational geometry, most notably the turnpike problem, where one is given distance information and asks to reconstruct the underlying point set on the line~\cite{SSL90}.

The problem can be viewed as an idealized one-dimensional distance-based network-localization problem. Vertices represent agents or sensors constrained to a line, and queried edges represent available pairwise ranging measurements. Line rigidity asks whether the measurement graph guarantees unique localization up to the unavoidable global isometries. Rigidity-theoretic conditions for unique localization have an established role in sensor networks~\cite{Eren04}. In this interpretation, our theorem gives a compact, exactly verifiable counterexample whenever a proposed measurement topology fails to guarantee unique localization.

The cost of a non-adaptive algorithm as in Box~\ref{box:pp} is the number of queried pairs, namely $|S|$. Damaschke~\cite{Dam03} initiated the study of this query-efficiency problem and showed that there is a non-adaptive algorithm of cost $8n/5$, together with a non-matching lower bound of $4n/3$. (Both bounds above suppress additive constant terms). He also showed that allowing two rounds of adaptivity, meaning that the second batch of queries may depend on the answers to the first batch, gives an algorithm of cost $3n/2$. Subsequent work improved the bounds obtainable with a bounded number of adaptive rounds; see, for example,~\cite{CLSY07,AM10,AM15} and the references therein.

The results mentioned above concern the cost of designing point-placement algorithms: how few distance queries suffice to reconstruct the points? In this paper we focus on a different question. Suppose we are given a proposed non-adaptive query set $S$. If $S$ is not correct, then there exist two non-equivalent placements of the points that give the same answers on all queried pairs. We ask whether such a failure of correctness always admits a succinct certificate. Equivalently, whenever a query graph is not line rigid, must there be two non-equivalent embeddings of polynomial bit complexity that witness this non-rigidity?

The bit-complexity requirement is essential algorithmically. The definition initially provides embeddings over $\mathbb{R}$, whose coordinates need not have finite binary representations. Thus, the existence of a real witness does not automatically provide a small-sized certificate.

This recognition problem has also been studied in rigidity theory. Garamv{\"o}lgyi~\cite{Gar22} showed that deciding whether a graph admits two non-equivalent injective realizations in $\mathbb{R}^1$ with the same edge lengths is $\mathsf{NP}$-complete (more generally, he also considered quasi-injective realizations). In our terminology, the injective case is exactly the problem of deciding line non-rigidity for point placements with pairwise distinct locations.

Garamv{\"o}lgyi's proof technique of containment in \textsf{NP} also gives another route to small witnesses. Indeed, his proof shows that two non-equivalent one-dimensional realizations with the same edge lengths can be converted into a non-trivial grid-like realization in two dimensions with the same edge lengths. Conversely, he also showed that every grid-like realization can be folded back onto the line to obtain two non-equivalent one-dimensional realizations. Unpacking this latter step, one can choose the resulting one-dimensional coordinates to have small bit complexity. Thus, polynomial-size witnesses for line non-rigidity can also be extracted from Garamv{\"o}lgyi's framework.
By contrast, our proof starts from an arbitrary real witness to non-rigidity and shows, using our avoidance version of Siegel's lemma (Lemma~\ref{lem:main}), that it can be replaced by an integral witness of polynomial bit complexity. This gives a direct algebraic certificate theorem for the point placement problem: whenever a query graph is not line rigid, its failure can be witnessed by two non-equivalent integer embeddings of small bit complexity.

We prove the following direct small-witness theorem for point placement on the line, using our main lemma (Lemma~\ref{lem:main}).

\begin{restatable}{theorem}{smallembedding}\label{thm:np}
Let $N=2n+|S|$. If $S$ is not line rigid, then there exist non-equivalent embeddings $x,y\in\mathbb{Z}^n$ yielding the same answers to all queries in $S$, with pairwise distinct coordinates in each embedding, and satisfying
\[
x_i,y_i \in \mathbb{Z}\cap \left[-N^{N/2+3},N^{N/2+3}\right]
\]
for every $i\in[n]$.
\end{restatable}

The proof of Theorem~\ref{thm:np} has two cases. If the query graph is disconnected, we give explicit small integer embeddings by translating one connected component while leaving the others fixed. If the query graph is connected, let $\mathbf{x},\mathbf{y}\in\mathbb{R}^n$ be two non-equivalent embeddings yielding the same queried distances. For each queried pair $\cbra{i,j}\in S$, let $b_{ij}=|\mathbf{x}_i-\mathbf{x}_j|=|\mathbf{y}_i-\mathbf{y}_j|$, and fix the signs of $\mathbf{x}_i-\mathbf{x}_j$ and $\mathbf{y}_i-\mathbf{y}_j$. With these signs fixed, the equal-distance constraints become a homogeneous linear system in the variables $(\mathbf{x},\mathbf{y},\mathbf{b})$. The requirement that the coordinates in each embedding are pairwise distinct is exactly the requirement that the linear forms $\mathbf{x}_i-\mathbf{x}_j$ and $\mathbf{y}_i-\mathbf{y}_j$ do not vanish, for all $i<j$. Thus a real witness to non-rigidity gives a real kernel vector avoiding a polynomial-size family of hyperplanes. Lemma~\ref{lem:main} then produces an integral kernel vector of polynomial bit complexity avoiding the same hyperplanes, which gives the desired integer embeddings.

Consequently, line non-rigidity has a direct geometric certificate of polynomial size: the verifier is given two integer embeddings and checks that their coordinates are pairwise distinct, that they are non-equivalent, and that they agree on all queried distances. Thus our proof recovers the $\mathsf{NP}$ membership of line non-rigidity via an explicit arithmetic small-witness theorem.

The remainder of the paper is organized as follows. Section~\ref{sec:prelims} introduces notation and preliminaries. Section~\ref{sec:notgiven} proves our generalized version of Siegel's lemma and applies it to obtain the small-witness theorem for point placement on the line. Finally, Section~\ref{sec:conclusions} concludes the paper.

\section{Preliminaries}\label{sec:prelims}
All logarithms in this paper are base 2. For a positive integer $n$, we use $[n]$ to denote the set $\cbra{1, 2, \dots, n}$. For a square matrix $A$, we denote its adjugate matrix as $\adj(A)$.
We require the following statements.

\begin{lemma}[Hadamard's inequality, \cite{Had93}]\label{lem:hadamard}
    Let $A \in \mathbb{R}^{n \times n}$ be an invertible matrix with entries in $[-B, B]$. Then \(|\mathrm{det}(A)| \leq B^{n}n^{n/2}\).
\end{lemma}

\subsection{Point placement problem on the line}
Recall the (non-adaptive) point placement problem from Box~\ref{box:pp} in Section~\ref{sec:intro}. Let $S\subseteq \binom{[n]}{2}$ be a set of pairwise distance queries. An \emph{embedding} is a vector $\mathbf{x}\in\mathbb{R}^n$, where $\mbx_i$ denotes the location of vertex $i$ on the line. We say that an embedding is \emph{valid} if $\mbx_i \neq \mbx_j$ for all $i \neq j \in [n]$. Given a valid embedding $\mathbf{x}$, each query $\{i,j\}\in S$ returns the distance 
$b_{ij}=|\mbx_i-\mbx_j|$.
Fix an arbitrary orientation for each queried pair $\{i,j\}\in S$. Then there exists a unique sign pattern $\sigma\in\{\pm1\}^{S}$ such that
$\mbx_i-\mbx_j=\sigma_{ij}b_{ij}$ for all $\{i,j\}\in S$.
That is, $\sigma_{ij}$ records whether $\mbx_i>\mbx_j$ or $\mbx_i<\mbx_j$. Two embeddings $\mathbf{x},\mathbf{y}\in\mathbb{R}^n$ are said to be \emph{equivalent} if one can be obtained from the other by a global translation and/or reflection, i.e., if there exists $c\in\mathbb{R}$ such that either $\mathbf{x}=\mathbf{y}+c\mathbf{1}$, or $\mathbf{x}=-\mathbf{y}+c\mathbf{1}$, where $\mathbf{1}=(1,\dots,1)^\top$. Otherwise, we say that the embeddings are \emph{non-equivalent}.

The query set $S$ naturally defines an undirected graph on vertex set $[n]$, with an edge $\{i,j\}$ present if and only if $\{i,j\}\in S$. We say that this graph, or equivalently the query set $S$, is \emph{line rigid} if for every distance vector $\mathbf{b}\in\mathbb{R}_{> 0}^{S}$, any two valid embeddings $\mathbf{x},\mathbf{y}\in\mathbb{R}^n$ consistent with $\mathbf{b}$ are equivalent. Equivalently, $S$ is line rigid if the queried distances uniquely determine the embedding up to global translation and reflection.

We say that $S$ is \emph{not line rigid} if there exist non-equivalent valid embeddings $\mathbf{x},\mathbf{y}\in\mathbb{R}^n$ yielding identical answers to all queries in $S$.

We now formally define the decision problems studied in this paper.

\begin{definition}[\LR]
The input is an integer $n$ and a query set $S\subseteq \binom{[n]}{2}$.
The output is \textsc{Yes} if $S$ is line rigid, i.e., if for every valid embedding $\mathbf{x}\in\mathbb{R}^n$, any valid embedding $\mathbf{y}\in\mathbb{R}^n$ satisfying
$|\mathbf{x}_i-\mathbf{x}_j|=|\mathbf{y}_i-\mathbf{y}_j|$ for all $\{i,j\}\in S$
is equivalent to $\mathbf{x}$ up to translation and reflection (i.e., $\mathbf{y} = \pm \mathbf{x} + c\mathbf{1}$ for some $c \in \mathbb{R}$).
The output is \textsc{No} otherwise.
\end{definition}

The complementary problem is denoted by $\NLR$. 
Thus an instance $(n,S)$ is a \textsc{Yes}-instance of $\NLR$ if there exist two non-equivalent valid embeddings $\mathbf{x},\mathbf{y}\in\mathbb{R}^n$ such that
$|\mathbf{x}_i-\mathbf{x}_j|=|\mathbf{y}_i-\mathbf{y}_j|$ for all $\{i,j\}\in S$.

\section{On the Existence of Small Embeddings}\label{sec:notgiven}
Recall from Section~\ref{sec:prelims} that $S$ is not line rigid if there exist two non-equivalent valid embeddings $\mathbf{x},\mathbf{y}\in\mathbb{R}^n$ that yield the same distances on every queried pair in $S$. Here, non-equivalent means not related by the symmetries of the line: there is no $c\in\mathbb{R}$ such that $\mathbf{x}=\mathbf{y}+c\mathbf{1}$ or $\mathbf{x}=-\mathbf{y}+c\mathbf{1}$.

If the query graph is disconnected, then it is immediately not line rigid, since one connected component may be translated independently without changing any queried distances. 
For example, if $S=\{\{1,2\},\{3,4\}\}$, then the embeddings
$x=(0,1,2,3)$ and $y=(0,1,6,7)$
yield the same queried distances and induce the same sign pattern on every queried edge, yet they are not equivalent. 
The following lemma shows that, for connected query graphs, the queried distances together with the sign pattern determine a valid embedding up to the natural symmetries of the line.
\begin{lemma}\label{lem:sign-pattern}
Let $G=([n],S)$ be connected, and let $\mathbf{x},\mathbf{y}\in\mathbb{R}^n$ be two valid embeddings yielding the same queried distances. Let $\sigma,\sigma'\in\{\pm1\}^{S}$ be their induced sign patterns. If $\sigma=\sigma'$, then $\mathbf{x}$ and $\mathbf{y}$ differ by a global translation. If $\sigma=-\sigma'$, then they differ by a global reflection followed by a translation.
\end{lemma}
\begin{proof}
Let $\mathbf b\in\mathbb R_{>0}^{S}$ denote the common queried distance vector of $\mathbf{x}$ and $\mathbf{y}$.
Suppose first that $\sigma=\sigma'$. Then, for every queried edge $\{i,j\}\in S$,
$x_i-x_j=\sigma_{ij}b_{ij}
=\sigma'_{ij}b_{ij}
=y_i-y_j
$. Hence $x_i-y_i=x_j-y_j$ for every edge $\{i,j\}\in S$. Since $G$ is connected, for any two vertices $u,v\in[n]$ there is a path from $u$ to $v$, and the above equality propagates along this path. Therefore $x_i-y_i$ is the same constant for every $i \in [n]$, and therefore
$\mathbf{x}=\mathbf{y}+c\mathbf{1}$ for some $c\in\mathbb{R}$.
Suppose now that $\sigma=-\sigma'$. Then, for every queried edge $\{i,j\}\in S$,
$x_i-x_j
=\sigma_{ij}b_{ij}
=-\sigma'_{ij}b_{ij}
=-(y_i-y_j).
$
Thus $x_i+y_i=x_j+y_j$ for every edge $\{i,j\}\in S$. Since $G$ is connected, this equality again propagates along paths, and therefore $x_i+y_i$ is the same constant for every $i \in [n]$. Thus $\mathbf{x}=-\mathbf{y}+c\mathbf{1}$ for some $c \in \mathbb{R}$.
\end{proof}
For a connected query graph, Lemma~\ref{lem:sign-pattern} shows that if two valid embeddings yielding the same queried distances induce sign patterns $\sigma,\sigma'\in\{\pm1\}^{S}$, then $\sigma=\sigma'$ implies translation equivalence, while $\sigma=-\sigma'$ implies equivalence under reflection and translation. Hence, for a connected query graph, non-equivalent valid embeddings yielding the same queried distances necessarily satisfy $\sigma\neq\pm\sigma'$. Consequently, if the connected query graph is not line rigid, there exist 
$\sigma,\sigma'\in\{\pm1\}^{S}, \sigma\neq\pm\sigma',\mathbf{b}\in\mathbb{R}_{>0}^{S}
$
such that
$\mbx_i-\mbx_j-\sigma_{ij}b_{ij}=0, \mby_i-\mby_j-\sigma'_{ij}b_{ij}=0$ for all $\{i,j\}\in S$.

Recall our main theorem below, which we prove in this section. It shows that if $S$ is not line rigid, then there exist non-equivalent embeddings $\mathbf{x},\mathbf{y}$, whose coordinates have polynomial bit complexity, such that $\mathbf{x}$ and $\mathbf{y}$ yield identical answers to every query in $S$.

\smallembedding*

The following corollary follows almost immediately.
\begin{corollary}\label{cor:main}
    $\LR\in\mathsf{coNP}$.
\end{corollary}
While the result above already follows from previous work~\cite{Gar22}, our proof uses completely different techniques.
\begin{proof}[Proof of Corollary~\ref{cor:main}]
    It suffices to show that \(\NLR\in\mathsf{NP}\). 
    Let $S$ be a set of queries corresponding to a \textsc{Yes}-instance of $\NLR$. Theorem~\ref{thm:np} implies existence of two non-equivalent embeddings $\mathbf{x,y}$ yielding the same set of answers on $S$, such that the points within each embedding are pairwise distinct, integer-valued, and bounded in absolute value by $B:=N^{N/2+3}$, where $N=2n+|S|$. Thus an $\mathsf{NP}$ witness for the invalidity of $S$ is simply the descriptions of the embeddings $\mathbf{x, y}$ obtained above. An integer coordinate in $[-B,B]$ can be encoded using $O(1+\log B)$ bits. For the bound supplied by Theorem~\ref{thm:np},
\[
\log B=\log\bigl(N^{N/2+3}\bigr)=\left(\frac N2+3\right)\log N=O(N\log N).
\]
Thus each coordinate uses $O(N\log N)$ bits, and the $2n$ coordinates of the two embeddings together use $O(nN\log N)$ bits. Let $\ell$ denote the length of the usual binary encoding of $(n,S)$. If $|S|<n-1$, then the query graph is disconnected, and the verifier accepts with the empty certificate since the graph is not line rigid in this case (see the discussion preceding Lemma~\ref{lem:sign-pattern}). We may therefore assume that $|S|\ge n-1$. In this case, $n\le |S|+1$ and hence $N=2n+|S|=O(\ell)$. Consequently, the two embeddings together have length polynomial in $\ell$, which is polynomial in $n$ since $|S| \leq \binom{n}{2}$.

    In the remaining case, the verifier checks that for each $\cbra{i,j} \in S$, it is the case that $|\mathbf{x}_i - \mathbf{x}_j| = |\mathbf{y}_i - \mathbf{y}_j|$ (which is guaranteed to be true by Theorem~\ref{thm:np}). It also checks that the coordinates in each embedding are pairwise distinct, the values $\mbx_i-\mby_i$ must not all be equal (ruling out a translation), and the values $\mbx_i+\mby_i$ must not all be equal (ruling out a reflection followed by a translation). Since each number involved is represented by $\mathrm{poly}(n)$ bits, and subtractions only take polynomial time, the verification process described above runs in polynomial time. This concludes the proof.
\end{proof}

We first show how Theorem~\ref{thm:np} follows from Lemma~\ref{lem:main}, and then we prove Lemma~\ref{lem:main}.

\begin{proof}[Proof of Theorem~\ref{thm:np}]
Suppose $S$ is not line rigid.
If the query graph is disconnected, let $C$ be the vertex set of one connected component. Set $\mathbf{x}_i=i$ for every $i\in[n]$, and obtain $\mathbf{y}$ by leaving the points in $\bar{C}$ unchanged and translating every vertex of $C$ by $2n$. Since the original coordinates lie in $[1,n]$, the translated coordinates lie in the disjoint interval $[2n+1,3n]$. Hence both embeddings have pairwise distinct integer coordinates and agree on every queried distance.
Since the graph is disconnected, both $C$ and its complement are non-empty. Choose $i\in C$ and $j\notin C$. Their original distance satisfies $|\mbx_i-\mbx_j|=|i-j|\le n-1$. In the new embedding, $|\mby_i-\mby_j|=|i+2n-j|\ge 2n-(n-1)=n+1$. Thus the distance between these two labelled vertices changes. Every global translation or reflection preserves all pairwise distances, so neither can take $\mathbf x$ to $\mathbf y$. All coordinates have absolute value at most $3n$. Moreover, $n\ge2$ and $N\ge2n\ge4$, so $N^{N/2+3}\ge N^2\ge4n^2\ge3n$. The required coordinate bound therefore also holds.

Thus the theorem holds in this case, and we may henceforth assume that the query graph is connected. Since $S$ is not line rigid, let $\mathbf{x}^*,\mathbf{y}^*\in\mathbb{R}^n$ be two non-equivalent valid embeddings yielding the same queried distances. Let $\sigma,\sigma'\in\{\pm1\}^{S}$ be the sign patterns induced by $\mathbf{x}^*$ and $\mathbf{y}^*$, respectively. By Lemma~\ref{lem:sign-pattern}, we have $\sigma\neq\pm\sigma'$. Therefore there exists a positive distance vector $\mathbf b^*\in\mathbb R^S_{>0}$ such that
\[
\mbx_i^*-\mbx_j^*-\sigma_{ij}b^*_{ij}=0,\qquad \mby_i^*-\mby_j^*-\sigma'_{ij}b^*_{ij}=0
\qquad \forall\{i,j\}\in S.
\]
Let \(\mathbf z^*=(\mathbf x^*,\mathbf y^*,\mathbf b^*)\). We write the above system as \(A\mathbf z=0\), where \(\mathbf z=(\mathbf x,\mathbf y,\mathbf b)\in\mathbb R^{2n+|S|}\) and \(A\in\{-1,0,1\}^{2|S|\times(2n+|S|)}\). Thus \(\mathbf z^*\in\ker(A)\). Since the point locations in \(\mathbf x^*\) and \(\mathbf y^*\) are pairwise distinct, for every \(i<j\) we have \(\mbx_i^*\neq \mbx_j^*\) and \(\mby_i^*\neq \mby_j^*\).

For every pair \(i<j\), define linear functionals
\[
L^\mbx_{ij}(\mathbf z)=\mbx_i-\mbx_j,\qquad L^\mby_{ij}(\mathbf z)=\mby_i-\mby_j.
\]
There are $\binom n2$ functionals for each of the two embeddings, giving $t=2\binom n2=n(n-1)$ in total. When $n=1$, any two embeddings differ by a translation, so a non-rigid graph must have $n\ge2$. Hence $t\ge1$. Since the graph is also connected in the present case, it has at least one edge, so the matrix $A$ has a positive number $m=2|S|$ of rows.

Every one of these functionals is non-zero on $\mathbf z^*$, by validity of the original embeddings. In particular, $\mathbf z^*\ne0$. Since $A\mathbf z^*=0$, the kernel of $A$ has positive dimension. Rank-nullity therefore gives $r=\rank(A)<N$. The matrix entries belong to $\{-1,0,1\}$, so we may apply Lemma~\ref{lem:main} with $B=1$. It gives an integer vector $\mathbf z=(\mathbf x,\mathbf y,\mathbf b)\in\ker(A)$ on which none of the functionals vanishes, with
\[
\|\mathbf z\|_\infty\le (N-r)(t+1)r^{r/2}.
\]
The non-vanishing conditions say exactly that $\mbx_i\ne\mbx_j$ and $\mby_i\ne\mby_j$ for every $i<j$, so both new embeddings are valid.

To obtain the bound in the theorem, first note that $N-r\le N$ and $t+1=n(n-1)+1\le n^2\le N^2$.

For $1\le r<N$, we also have $r^{r/2}\le N^{r/2}\le N^{N/2}$. If $r=0$, the rank-dependent factor is $1$ by the convention in Lemma~\ref{lem:main}, and the same upper bound holds. Combining these estimates gives
\[
\|\mathbf z\|_\infty\le N\cdot N^2\cdot N^{N/2}=N^{N/2+3}.
\]
In particular, every coordinate of $\mathbf x$ and $\mathbf y$ has absolute value at most the claimed bound.

Since \(\mathbf z\in\ker(A)\), for every \(\{i,j\}\in S\) we have
\[
\mbx_i-\mbx_j=\sigma_{ij}b_{ij},\qquad \mby_i-\mby_j=\sigma'_{ij}b_{ij}.
\]
Hence \(|\mbx_i-\mbx_j|=|\mby_i-\mby_j|\), so \(\mathbf x\) and \(\mathbf y\) yield the same answers to all queries in \(S\). The inequalities \(\mbx_i\neq \mbx_j\) and \(\mby_i\neq \mby_j\) ensure that the coordinates in each embedding are pairwise distinct. It remains to prove that the new embeddings are non-equivalent. The lemma guarantees non-vanishing of the specified functionals, but it does not guarantee that the auxiliary coordinates $b_{ij}$ are positive. We therefore cannot simply regard $\sigma$ and $\sigma'$ as the sign patterns of the new embeddings.

Instead, we use the relation between the signed differences in the two embeddings. For every queried edge, $\mbx_i\ne\mbx_j$, so $\mbx_i-\mbx_j=\sigma_{ij}b_{ij}$ implies $b_{ij}\ne0$. Multiplying $\mby_i-\mby_j=\sigma'_{ij}b_{ij}$ by $\sigma'_{ij}$ gives $b_{ij}=\sigma'_{ij}(\mby_i-\mby_j)$. Substituting this into the equation for $\mathbf x$ yields $\mbx_i-\mbx_j=\sigma_{ij}\sigma'_{ij}(\mby_i-\mby_j)$. Because $\sigma\ne\sigma'$, there is an edge on which $\sigma_{ij}\sigma'_{ij}=-1$. Because $\sigma\ne-\sigma'$, there is also an edge on which $\sigma_{ij}\sigma'_{ij}=+1$.

If $\mathbf x=\mathbf y+c\mathbf1$ for some $c$, then $\mbx_i-\mbx_j=\mby_i-\mby_j$ on every edge. On an edge with product $-1$, the displayed relation also gives $\mbx_i-\mbx_j=-(\mby_i-\mby_j)$. These two equalities force $\mby_i=\mby_j$, contradicting validity. Thus no global translation relates the embeddings.

If $\mathbf x=-\mathbf y+c\mathbf1$ for some $c$, then $\mbx_i-\mbx_j=-(\mby_i-\mby_j)$ on every edge. On an edge with product $+1$, the displayed relation instead gives $\mbx_i-\mbx_j=\mby_i-\mby_j$, again forcing $\mby_i=\mby_j$. This excludes a global reflection followed by translation as well. The two embeddings are therefore non-equivalent. This proves the theorem.
\end{proof}

\begin{proof}[Proof of Lemma~\ref{lem:main}]
Let $r=\rank(A)$ and put $k=N-r$. Since $r<N$, we have $k\ge1$. Write $H=B^r r^{r/2}$ when $r\ge1$, and put $H=1$ when $r=0$. We first construct $k$ integral vectors $\mathbf w_1,\ldots,\mathbf w_k$ that form a basis of the real vector space $\ker(A)$ and satisfy
\[
\|\mathbf w_\ell\|_\infty\le H \qquad \text{for every }\ell\in[k].
\]
We will then choose small integer coefficients so that a linear combination of these vectors avoids every functional $L_a$.

If $r=0$, then $A$ is the zero matrix, so $\ker(A)=\mathbb R^N$ and $k=N$. Take $\mathbf w_1,\ldots,\mathbf w_N$ to be the standard basis vectors of $\mathbb R^N$. They have integer coordinates, span the kernel, and each has infinity norm $1=H$. This completes the basis construction in this case; the coefficient-selection argument below applies to these vectors as well.

Suppose now that $r\ge1$. Choose $r$ linearly independent rows of $A$, and let $R$ be the $r\times N$ matrix consisting of those rows. The row rank of $R$ is $r$. Since row rank equals column rank, $R$ has $r$ linearly independent columns. By reordering the variables so that these columns come first, we may write the selected rows as
\[
(C\;D), \qquad C\in\mathbb Z^{r\times r},\quad D\in\mathbb Z^{r\times k},
\]
where $C$ is invertible. All entries of $C$ and $D$ are entries of $A$, so they have absolute value at most $B$.

This reordering must also be applied to the witness and the functionals. More explicitly, write the original variables as $\mathbf z=P\mathbf v$ for the permutation matrix $P$ implementing this reordering. The reordered matrix is $AP$, the witness is $P^{-1}\mathbf z^*$, and the reordered functionals are $\mathbf v\mapsto L_a(P\mathbf v)$. Thus the reordered witness is still in the kernel and still avoids every reordered functional. A coordinate permutation also preserves integrality and the infinity norm. For the rest of the construction, we use the notation $A$, $\mathbf z^*$, and $L_a$ for these reordered objects; at the end we return to the original coordinates.

The selected rows are linearly independent and their number is $r=\rank(A)$, so they form a basis for the row space of $A$. Consequently,
\[
A\mathbf v=0 \quad\Longleftrightarrow\quad (C\;D)\mathbf v=0.
\]
Indeed, the forward implication holds because the selected equations are among the equations of $A$. For the reverse implication, every row of $A$ is a linear combination of the selected rows, so a vector satisfying all selected equations satisfies every row equation of $A$.

Partition the variables as $\mathbf v=(\mathbf v_P,\mathbf v_F)$, with $r$ pivot coordinates and $k$ free coordinates. The selected equations give
\[
C\mathbf v_P+D\mathbf v_F=0
\quad\Longleftrightarrow\quad
\mathbf v_P=-C^{-1}D\mathbf v_F.
\]
For each $\ell\in[k]$, let $\mathbf e_\ell$ be the $\ell$th standard basis vector of $\mathbb R^k$. Choosing $\mathbf v_F=\mathbf e_\ell$ gives a kernel vector with upper block $-C^{-1}D\mathbf e_\ell$. Multiplying each of these kernel vectors by the same non-zero integer $\det(C)$ gives
\[
\mathbf w_\ell=
\begin{pmatrix}
-\adj(C)D\mathbf e_\ell\\
\det(C)\mathbf e_\ell
\end{pmatrix},
\qquad \ell\in[k],
\]
where we used $C^{-1}=\adj(C)/\det(C)$.

We verify integrality and kernel membership separately. Since $C$ is an integer matrix, $\det(C)$ is an integer. Each entry of $\adj(C)$ is a signed determinant of an integer submatrix, and hence is also an integer. For $r=1$, $\adj(C)=1$, which has the same integrality property. The matrices $D$ and the vectors $\mathbf e_\ell$ have integer entries too. It follows that every coordinate of $\mathbf w_\ell$ is an integer.

For membership in the kernel, use the identity $C\adj(C)=\det(C)I_r$, where $I_r$ is the $r\times r$ identity matrix. Direct multiplication gives
\[
\begin{aligned}
(C\;D)\mathbf w_\ell
&=C\bigl(-\adj(C)D\mathbf e_\ell\bigr)
  +D\bigl(\det(C)\mathbf e_\ell\bigr)\\
&=-\det(C)D\mathbf e_\ell+\det(C)D\mathbf e_\ell\\
&=0.
\end{aligned}
\]
The equality of kernels established above therefore implies $A\mathbf w_\ell=0$.

To verify linear independence, suppose $\sum_{\ell=1}^k\gamma_\ell\mathbf w_\ell=0$ for real coefficients $\gamma_1,\ldots,\gamma_k$. Looking at the last $k$ coordinates gives
\[
\det(C)\sum_{\ell=1}^k\gamma_\ell\mathbf e_\ell=0.
\]
Since $\det(C)\ne0$, all the coefficients $\gamma_\ell$ must vanish. Thus the $k$ vectors are linearly independent. By rank-nullity, $\dim\ker(A)=N-r=k$, so they form a basis of the real kernel. Only this real spanning property is needed; the vectors need not form a basis of the integer kernel lattice.

We next bound their coordinates. Fix $\ell\in[k]$ and put $\mathbf d=D\mathbf e_\ell$, which is the $\ell$th column of $D$. Let $\mathbf u$ be the unique solution to $C\mathbf u=\mathbf d$. For $i\in[r]$, Cramer's rule and the adjugate formula give, respectively,
\[
u_i=\frac{\det(C_i(\mathbf d))}{\det(C)},
\qquad
\mathbf u=C^{-1}\mathbf d=\frac{\adj(C)\mathbf d}{\det(C)},
\]
where $C_i(\mathbf d)$ denotes $C$ with its $i$th column replaced by $\mathbf d$. Comparing the $i$th coordinates and multiplying by $\det(C)\ne0$ gives
\[
(\adj(C)\mathbf d)_i=\det(C_i(\mathbf d)).
\]
Since the upper block of $\mathbf w_\ell$ is $-\adj(C)\mathbf d$, its $i$th coordinate is therefore
\[
(\mathbf w_\ell)_i=-\det(C_i(\mathbf d)), \qquad i\in[r].
\]
Every entry of $C_i(\mathbf d)$ has absolute value at most $B$: its unchanged columns come from $C$, and its replacement column is a column of $D$. Applying Hadamard's inequality (Lemma~\ref{lem:hadamard}) gives
\[
|\det(C_i(\mathbf d))|\le B^r r^{r/2}=H.
\]
If the replacement matrix is singular, its determinant is zero and the same bound holds. Applying Hadamard's inequality to $C$ also gives $|\det(C)|\le H$. The last $k$ coordinates of $\mathbf w_\ell$ are either $0$ or $\det(C)$, so they satisfy the same bound as the upper coordinates. Hence $\|\mathbf w_\ell\|_\infty\le H$ for every $\ell\in[k]$.

In both cases, $r=0$ and $r\ge1$, we have now constructed integral vectors forming a basis of the real kernel, with the required coordinate bounds. Since $\mathbf z^*$ belongs to this kernel, there are real coefficients $\beta_1,\ldots,\beta_k$ such that
\[
\mathbf z^*=\sum_{\ell=1}^k\beta_\ell\mathbf w_\ell.
\]
For each $a\in[t]$, at least one index $\ell_a\in[k]$ satisfies $L_a(\mathbf w_{\ell_a})\ne0$. Otherwise linearity would give
\[
L_a(\mathbf z^*)=\sum_{\ell=1}^k\beta_\ell L_a(\mathbf w_\ell)=0,
\]
contrary to the hypothesis.

We seek integer coefficients $\alpha_1,\ldots,\alpha_k\in[t+1]$ such that $\mathbf z=\sum_{\ell=1}^k\alpha_\ell\mathbf w_\ell$ avoids every functional. There are $(t+1)^k$ possible coefficient choices. Fix $a\in[t]$. The choices forbidden by $L_a$ satisfy
\[
\sum_{\ell=1}^k\alpha_\ell L_a(\mathbf w_\ell)=0.
\]
After fixing the $k-1$ coefficients other than $\alpha_{\ell_a}$, this equation determines at most one value of $\alpha_{\ell_a}$, because $L_a(\mathbf w_{\ell_a})\ne0$. Explicitly, that value would have to be
\[
\alpha_{\ell_a}
=-\frac{\sum_{\ell\ne\ell_a}\alpha_\ell L_a(\mathbf w_\ell)}{L_a(\mathbf w_{\ell_a})}.
\]
This value need not belong to $[t+1]$, but in any event there is at most one forbidden value. There are $(t+1)^{k-1}$ ways to choose the other coefficients. Thus $L_a$ forbids at most $(t+1)^{k-1}$ grid points. Taking the union over the $t$ functionals, the number of forbidden choices is at most
\[
t(t+1)^{k-1}<(t+1)^k.
\]
At least one coefficient choice therefore remains. For that choice, $L_a(\mathbf z)\ne0$ for every $a\in[t]$.

Since the coefficients and the vectors $\mathbf w_\ell$ are integral, $\mathbf z$ is integral. It belongs to the kernel because it is a linear combination of kernel vectors. Finally, $|\alpha_\ell|\le t+1$, so the triangle inequality gives
\[
\|\mathbf z\|_\infty
\le\sum_{\ell=1}^k|\alpha_\ell|\,\|\mathbf w_\ell\|_\infty
\le k(t+1)H
=(N-r)(t+1)H.
\]
For $r\ge1$, returning to the original coordinate order gives $P\mathbf z$. This vector belongs to the original kernel, and the definition of the reordered functionals ensures that it avoids every original $L_a$. Its coordinates are integers and its infinity norm is unchanged. For $r=0$, no reordering was needed.

An integer of absolute value at most $M$ can be encoded using $O(1+\log(M+1))$ bits, including its sign. Here $M=(N-r)(t+1)H$. Since $N-r\le N$, taking logarithms gives the stated bound
\[
O\bigl(\log N+\log(t+1)+r\log B+r\log(\max\{2,r\})\bigr)
\]
for each coordinate. When $r=0$, this follows from $H=1$; the term $\log(t+1)\ge1$ also absorbs the constant encoding overhead.
\end{proof}

\begin{remark}
The counting step in the proof of Lemma~\ref{lem:main} can alternatively be obtained from the degree-one case of the Schwartz--Zippel lemma~\cite{Sch80}, applied to each non-zero linear polynomial $p_a(\alpha_1,\ldots,\alpha_k)=L_a(\sum_{\ell=1}^k\alpha_\ell\mathbf w_\ell)$. We thank an anonymous reviewer for pointing out this alternative counting argument.
\end{remark}

\section{Conclusions}\label{sec:conclusions}
The main contribution of this work is a linear-algebraic approach to constructing small witnesses for geometric rigidity problems. Rather than relying on reductions to other combinatorial or graph-theoretic problems, we work directly with the linear system describing the realizations and show that every real witness can be replaced by one of polynomial bit complexity. The key ingredient is our avoidance version of Siegel’s lemma, which guarantees small integral kernel vectors satisfying a prescribed collection of non-vanishing constraints.

For the point placement problem on the line, this yields a direct geometric certificate for line non-rigidity: whenever a query graph is not line rigid, there exist two non-equivalent integer embeddings of polynomial bit complexity witnessing this fact. Thus the existence of succinct certificates follows directly from the geometry of the problem rather than through auxiliary graph-theoretic constructions.

We find our main technical lemma (Lemma~\ref{lem:main}) independently interesting and hope that it can be used to prove results in other areas.

\section*{Acknowledgements}
During the preparation of this work, the authors used OpenAI's ChatGPT (GPT 5.4 and GPT 5.5) to assist with improving the clarity and presentation of the manuscript and as a discussion aid when refining mathematical arguments. All scientific content, proofs, and conclusions were independently verified by the authors, who take full responsibility for the article. We thank anonymous reviewers for useful comments.

\bibliography{bibo}

\end{document}